\documentclass[runningheads,envcountsame,envcountsect,orivec]{llncs}
\usepackage[T1]{fontenc}
\usepackage{graphicx}
\usepackage[colorlinks=true,urlcolor=blue, citecolor=red,linkcolor=blue,linktocpage,pdfpagelabels, bookmarksnumbered,bookmarksopen]{hyperref}
\usepackage[hyperpageref]{backref}
\usepackage{color}

\usepackage{times}
\usepackage{amssymb}
\usepackage{amsmath,amsfonts}
\usepackage{amscd,upref,amstext}
\usepackage[shortlabels,inline]{enumitem}
\usepackage{stmaryrd}
\usepackage{caption}
\usepackage{algorithm}
\usepackage{algpseudocodex}
\usepackage{comment}
\usepackage{xspace}

\algrenewcommand\algorithmicrequire{\textbf{Input:}}
\algrenewcommand\algorithmicensure{\textbf{Output:}}
\makeatletter
\algnewcommand{\LineComment}[1]{\Statex \hskip\ALG@thistlm \(\triangleright\) #1}
\algnewcommand{\LeftComment}[1]{%
  \begingroup
  \setbool{algpx@rightComments}{false}%
  \Comment{#1}%
  \endgroup
}
\makeatother

\DeclareMathOperator{\rank}{rank}
\DeclareMathOperator{\spn}{span}

\newcommand{\R}{\mathbb{R}}

\newcommand{\F}{\mathbb{F}}
\newcommand{\Z}{\mathbb{Z}}
\newcommand{\bbK}{\mathbb{K}}

\newcommand{\mint}{\ensuremath{\mathsf{int}}}

\newcommand{\chimax}{\chi_{\max}}
\newcommand{\C}{\ensuremath{\mathcal{C}}}
\newcommand{\I}{\ensuremath{\mathcal{I}}}

\newcommand{\ve}{\varepsilon}

\newcommand{\Dt}{\ensuremath{\Delta}}
\newcommand{\poly}{\operatorname{poly}}

\newcommand{\dbrack}[1]{\ensuremath{\llbracket{#1}\rrbracket}}

\newcommand{\bx}{\ensuremath{\overline x}}

\newcommand{\es}{\ensuremath{\emptyset}}
\newcommand{\sse}{\subseteq} 
\newcommand{\assign}{\leftarrow}

\newcommand{\np}{{\em NP}\xspace} 
\newcommand{\nphard}{\np-hard\xspace}

\newcommand{\mat}{M}
\newcommand{\gset}{E}
\newcommand{\inds}{\I}
\newcommand{\rk}{r}
\newcommand{\ceil}[1]{\ensuremath{\bigl\lceil#1\bigr\rceil}}

\newcommand{\tp}{\otimes}

\newcommand{\snotein}[1]

\newtheorem{numclaim}[theorem]{Claim}
\newtheorem{fact}[theorem]{Fact}

\newlist{flenumerate}{enumerate}{2}
\setlist[flenumerate,1]{label=(\alph*), leftmargin=*, topsep=0.1ex, font=\upshape}
\newlist{flitemize}{itemize}{2}
\setlist[flitemize,1]{label=$\bullet$, leftmargin=*, topsep=0.1ex}

\newenvironment{proofbox}[1][Proof]%
{\renewcommand{\proofname}{{#1}}\begin{proof}}{\hfill\qed\end{proof}}
\newenvironment{proofof}[1]{\begin{proofbox}[Proof of {#1}]}{\end{proofbox}}

\makeatletter
\def\@citex[#1]#2{\leavevmode
  \let\@citea\@empty
  \@cite{\@for\@citeb:=#2\do
    {\@citea\def\@citea{,\penalty\@m\ }%
\edef\magic##1{\let##1\expandafter\noexpand\csname bibalias@\@citeb\endcsname}%
\magic\tmp \ifx\tmp\relax\else \let\@citeb\tmp\fi
     \edef\@citeb{\expandafter\@firstofone\@citeb\@empty}%
     \if@filesw\immediate\write\@auxout{\string\citation{\@citeb}}\fi
     \@ifundefined{b@\@citeb}{\hbox{\reset@font\bfseries ?}%
       \G@refundefinedtrue
       \@latex@warning
         {Citation `\@citeb' on page \thepage \space undefined}}%
       {\@cite@ofmt{\csname b@\@citeb\endcsname}}}}{#1}}
\def\bibalias#1#2{\expandafter\def\csname bibalias@#1\endcsname{#2}}
\makeatother

\usepackage[colorinlistoftodos,prependcaption,textsize=tiny]{todonotes}

\title{Improved Guarantees for Matroid-Intersection Coloring using Tensor Products}
\author{Stephen Arndt\inst{1} \and Jim Geelen\inst{2} \and Chaitanya Swamy\inst{2}}
\institute{Tepper School of Business, CMU, USA. \email{sarndt@andrew.cmu.edu}
\and Combinatorics \& Optimization, University of Waterloo, CANADA. 
\email{\{jfgeelen,cswamy\}@uwaterloo.ca}}
\date{}

\begin{document}

\bibalias{ArndtMPSZ26}{ArndtMoseleyPruhsSwamyZlatin2026}
\bibalias{ArndtMPZ26}{ArndtMPZ2026}
\bibalias{Edmonds68}{edmonds1968matroid}
\bibalias{BercziGILMS25}{berczi2025matroid}
\bibalias{BercziGILPS26}{BercziEtAl2026}
\bibalias{AharoniBGK25}{AharoniBergerGuoKotlar2025}
\bibalias{AharoniB06}{AharoniBerger2006}
\bibalias{BergerG25}{BergerGuo2025}
\bibalias{BercziSY21}{part_decomp_2}
\bibalias{ImMP21}{part_decomp_1}
\bibalias{LeichterMP21}{part_decomp_gammoid}
\bibalias{BercziS21}{BercziSchwarcz2021}

\maketitle

\begin{abstract}
%We consider the $k$-matroid-intersection coloring problem, and 
We present a polytime algorithm to color the intersection of $k$ matroids  
$\mat_1,\dots,\mat_k$ using $1+\sum_{i=1}^k \left(\chi(\mat_i)-1\right)$ colors, when the
input matroids admit efficiently-computable tensor products with uniform matroids. Notably,
this captures the broad class of representable matroids. Leveraging some prior work on efficiently coloring the intersection of one general matroid
and other partition matroids, we extend our result to the setting where we have one general matroid and all other matroids satisfy the stated tensor-product property. Our result is {\em tight}, both in terms of absolute bounds on the chromatic number, as also the approximation factor of $k$ that it implies for $k$-matroid-intersection coloring. It improves upon the previous-best algorithmic result, which uses
$2(2k-1)\max_{i=1}^k\{\chi(M_i)\}$ colors, and even improves upon previous-best
nonconstructive bounds, which use $(2k-1)\max_{i=1}^k\{\chi(M_i)\}$ colors and
$\chi(\mat_1)+\chi(\mat_2)$ colors with two matroids;  
these prior bounds however hold for general matroids. 
%\Stephen{Abstract looks good or want to edit?} 
\end{abstract}

\section{Introduction}
Matroids are fundamental discrete objects, and optimization problems over matroids
have been widely studied in the combinatorics, combinatorial optimization and
theoretical Computer Science (TCS) communities.
We consider %a natural and well-studied matroid-optimization problem called
the {\em $k$-matroid-intersection coloring} problem, wherein
%~\cite{ab06,AharoniBGK25,partredn1,partredn2,partredn3,BercziS21,gmpm_hard,horsch2024rainbow,arndt2025}. 
%In an instance of {\em ($k$-) matroid-intersection coloring}, 
we are given  
%An instance of matroid intersection coloring consists of a collection
$k$ matroids% 
\footnote{A matroid is a tuple $\mat=(\gset,\inds)$, where $\gset$ is a
finite set and $\inds\sse 2^{\gset}$ satisfies: (i) $\es\in\inds$; (ii) 
$B\in\inds, A\sse B \Rightarrow A\in\inds$; and (iii) if $A,B\in\inds$, $|A|<|B|$, then
$\exists e\in B-A$ such that $A\cup\{e\}\in\inds$. If $\mat$ satisfies (i), (ii), we call
$\mat$ an {\em independence system}.}
$\mat_1=(\gset,\inds_1),\ldots,\mat_k=(\gset,\inds_k)$ on a common ground set, and the goal
is to cover $\gset$ using the minimum number of {\em common independent sets}. 
A feasible solution consisting of $q$ common independent sets
$S_1,\ldots,S_q$ will often be called a {\em $q$-coloring} of $\mat_1,\ldots,\mat_k$,
%which is defined as the independence system
%$\Mint= \bigcap_{i=1}^k\mat_i=\bigl(\gset,\,\inds_{\mint}:=\bigcap_{i=1}^k\inds_i\bigr)$. 
%to denote the independence system representing the intersection of the $k$ matroids.
%Such a solution is called a {\em $q$-coloring} of $\mat_1,\ldots,\mat_k$, 
and we sometimes refer to this by saying that the elements in each $S_c$
are assigned ``color'' $c$; thus, we seek a solution using the fewest number of colors.
%Letting $\Mint=\bigl(\gset,\bigcap_{i\in[k]}\inds_i\bigr)$ denote the independence system
%representing the intersection of the $\mat_1,\ldots,\mat_k$, 
The optimal value of
the matroid-intersection coloring instance is called the {\em chromatic number} of
$\mat_1,\ldots,\mat_k$, and denoted $\chi(\mat_1,\ldots,\mat_k)$. (So $\chi(\mat)$ is
the optimal value with only one matroid $\mat$.) 
%which is the
%minimum number of independent sets of $\mat$ needed to cover its ground set.)

For $k=1$, the chromatic number can be computed efficiently~\cite{Edmonds68}, but the
problem is \nphard for all $k\geq 2$~\cite{BercziS21,gmpm_hard,horsch2024rainbow}, and  
%with a graphic matroid and partition matroid~\cite{} or three partition matroids. 
%Moreover, with two general matroids, it is also known that
it also known that computing the chromatic number exactly requires an exponential number
of independence-oracle calls~\cite{BercziS21}. 
Matroid-intersection coloring has been studied, both in the combinatorics literature,
where %the primary concern is often on obtaining 
chromatic-number upper bounds have often been obtained via 
nonconstructive%
\footnote{Since the problem has a finite solution space, by ``nonconstructive,'' we mean
not readily convertible to a polytime algorithm.} 
means~\cite{AharoniB06,AharoniBGK25,BergerG25}, and 
%more recently has attracted a great deal of work 
in the combinatorial-optimization and TCS literature, where one has witnessed much recent  
work on finding efficient approximation algorithms for the
problem~\cite{BercziSY21,ImMP21,LeichterMP21,ArndtMPZ26,ArndtMPSZ26}.   
%see, e.g.,~\cite{ImMP21,BercziSY21,ArndtMPZ26,ArndtMPSZ26} and the references therein. 
In general, the nonconstructive bounds have typically been much better than the
algorithmic bounds, although Arndt et al.~\cite{ArndtMPSZ26} were recently able to
significantly advance the constructive frontier, especially when $k=2$. The current
state-of-the-art is as follows: nonconstructively, there is a
$(2k-1)\max_{i=1}^k\chi(\mat_i)$ bound on the chromatic 
number~\cite{AharoniBGK25}, 
which can be improved to $\chi(\mat_1)+\chi(\mat_2)$ when $k=2$~\cite{BergerG25}, 
and algorithmically, one can obtain a
$2(2k-1)\max_{i=1}^k\chi(\mat_i)$-coloring~\cite{BercziCCLR26} (a very recent
improvement of the $k(k-1)\max_{i=1}^k\chi(\mat_i)$-coloring result
in~\cite{ArndtMPSZ26}).  

%While we have phrased matroid-intersection coloring as a covering problem, observe that
%one can always transform a solution to have pairwise-disjoint color-sets, so equivalently
%the goal is to partition $\gset$ into the smallest number of common independent sets.
%As is standard in matroid optimization, we assume that each input
%matroid is specified via an independence oracle or a rank oracle. 

\subsection{Our contributions}
We obtain significantly improved guarantees for matroid-intersection coloring via a
novel combinatorial approach that utilizes the notion of tensor products.

A {\em tensor product} (see also Definition~\ref{def:tensor_prod}) of two matroids
$\mat_1$, $\mat_2$ with ground sets $\gset_1$, 
$\gset_2$ respectively, and rank functions $\rk_1, \rk_2$ respectively, 
is a {\em matroid} on the ground set $\gset_1\times\gset_2$ whose rank function $\rk$
satisfies $\rk(X \times Y)=\rk_1(X)\rk_2(Y)$ for all 
$X \subseteq \gset_1, Y \subseteq \gset_2$. 
We use $\mat_1\otimes\mat_2$ to denote a tensor product of $\mat_1$ and
$\mat_2$.

In general, tensor products need not exist; also, they need not be unique even when they  
do exist. 
Our first result is that if the input matroids admit tensor products with
uniform matroids, then we can obtain a coloring %of $\Mint$ 
using at most
${1+\sum_{i=1}^k\bigl(\chi(\mat_i)-1\bigr)}$ colors. 
\mbox{For integers $b\geq a \geq 1$, 
let $U_{a,b}$ denote the rank-$a$ uniform matroid on $b$ elements.}  

\begin{theorem}\label{thm:main_tens} \label{mainres}
Let $\mat_1,\mat_2,\ldots,\mat_k$ be matroids on a common ground set.
Let $b=1+\sum_{i=1}^k \left(\chi(\mat_i)-1\right)$. 
Suppose that a tensor product $\mat_i \otimes U_{\chi(\mat_i),b}$ exists 
for all $i\in[k]$. %and all positive integers $b \geq a \geq 1$, 
%and has a polytime independence oracle. 
Then there is a %polynomial-time algorithm that returns a 
$b$-coloring of $\mat_1,\ldots,\mat_k$. %using at most colors. 

Moreover, if $\mat_i\otimes U_{\chi(\mat_i),b}$ admits a polytime independence oracle for
all $i\in[k]$, then such a $b$-coloring can be found in polynomial time.
\end{theorem}

One prominent setting where tensor products do exist and can be easily obtained,
is when both matroids are representable over a common field. %Recall that
A matroid $\mat=(\gset,\inds)$ is representable over a field $\F$ if there is a matrix
with entries in $\F$ and columns indexed by $\gset$ such that $S\in\inds$ iff the
corresponding columns are linearly independent. 
Representable matroids (i.e., matroids representable over some field) 
constitute a fairly broad class of matroids, which includes, for instance, uniform
matroids, partition matroids, and standard ``combinatorial matroids'' 
(i.e., \{laminar, transversal, graphic\} matroids and gammoids)~\cite{Oxley2011}.  
%transversal matroids, and gammoids~\cite{Oxley2011}. 
%\swamy{Are their other prominent classes to mention here? Transversal matroids? Other 
%  combinatorial matroids?}
When $\mat_1,\mat_2$ are both representable over a field $\F$, then %a tensor product of
$\mat_1\tp\mat_2$ can be obtained readily by taking the tensor product (also called
Kronecker product) of their corresponding matrices (Fact~\ref{reptensprod}). 
Since a matroid representable over a field $\F$ is also representable over any extension
of $\F$, and every uniform matroid admits a representation over a suitably large field
(Claim~\ref{unifrep}), it follows that if $\mat$ is representable (over some field), then
so is $\mat\tp U_{a,b}$ (Lemma~\ref{tpunif}). So we obtain the following corollary of
Theorem~\ref{mainres}. 

\begin{corollary}[{\bf Matroid-intersection coloring with representable matroids}]
\label{repcor}
Given representable matroids $\mat_1,\mat_2,\ldots,\mat_k$ on a common ground set,
there is a coloring of $\mat_1,\ldots,\mat_k$ using at most 
$1+\sum_{i=1}^k\bigl(\chi(\mat_i)-1\bigr)$ colors, and this can be found efficiently
given the representations of $\mat_1,\ldots,\mat_k$. 
\end{corollary}

Leveraging ideas in \cite{ArndtMPZ2026}, %\textcolor{blue}
which deals with coloring the intersection of an arbitrary matroid and $k-1$ partition
matroids, we can extend  
%Theorem~\ref{thm:main_tens} and Corollary~\ref{repcor} 
our guarantees to the setting where we have one additional arbitrary matroid.

\begin{theorem}\label{thm:main_gm_tens} \label{onegenthm}
Let $\mat_1,\mat_2,\ldots,\mat_k$ be matroids on a common ground set.
Let $b=1+\sum_{i=1}^k \left(\chi(\mat_i)-1\right)$. 
Suppose that a tensor product $\mat_i \otimes U_{\chi(\mat_i),b}$ exists 
for all $i=2,\ldots,k$, but matroid $\mat_1$ can be an {\em arbitrary} matroid.   
Then, there is a $b$-coloring of $\mat_1,\ldots,\mat_k$, which can be found in polytime
given polytime independence oracles for $\mat_1$, and 
$\mat_i\otimes U_{\chi(\mat_i),b}$ for all $i=2,\ldots,k$.

In particular, if $\mat_2,\ldots,\mat_k$ are representable matroids, then a $b$-coloring
can be found efficiently given a polytime independence oracle for $\mat_1$, and the
representations of $\mat_2,\ldots,\mat_k$.
\end{theorem}

It is worth noting that, since $\chimax:=\max_{i=1}^k\chi(\mat_i)$ is a lower bound on the 
chromatic number of $\mat_1,\ldots,\mat_k$, 
%the bounds in Theorem~\ref{mainres}, Corollary~\ref{repcor}
our results also yield a $k$-approximation algorithm for $k$-matroid-intersection  
coloring for the settings considered in Theorems~\ref{mainres}
and~\ref{onegenthm}. 
This factor is {\em tight} (even for partition matroids) in that
%In terms of approximation factor, 
there is a $k^{1-\ve}$-factor hardness of approximation, for any
$\ve>0$, when $k=\poly(|\gset|)$~\cite{ArndtMPZ26}, 
%it is known that one cannot approximate this problem 
obtained by reducing vertex coloring %on bounded-degree graphs 
to matroid-intersection
coloring with partition matroids.

While Theorem~\ref{onegenthm} subsumes Theorem~\ref{mainres}, it is instructive
to first present our ideas in the setting where the required tensor products exist for all
matroids, 
%(Section~\ref{tpsec}), before generalizing things to the setting where we allow one
%additional arbitrary input matroid (Section~\ref{gensec}), 
as this nicely illustrates the key role played by tensor products. 
%in the design and analysis of the algorithm.
We therefore present Theorem~\ref{mainres} (and Corollary~\ref{repcor}) separately, which
we prove in Section~\ref{tpsec}, and then generalize the result in Section~\ref{gensec} to
the setting where we allow one additional arbitrary input matroid. A key step that
facilitates this extension in a fairly seamless fashion is an abstract view of our
tensor-product-based matroid-intersection coloring algorithm that suitably encapsulates
the role of tensor products (see Section~\ref{abstraction} and Theorem~\ref{absthm}). 
%\textcolor{blue}
{This abstract view also captures the role of partition matroids in the greedy
algorithm for coloring the intersection of $k$ partition matroids, which uses the same 
$1+\sum_{i=1}^k\bigl(\chi(\mat_i)-1\bigr)$ number of colors. %Thus, an important
In a sense, one conceptual takeaway from our work is that, roughly speaking, coloring when
the required tensor products exist is ``as easy as'' coloring with partition
matroids. This also explains why we are easily able to replace partition matroids in the
work of~\cite{ArndtMPZ2026} with matroids having the tensor-product property, and extend
their results.}  

Note that the (polytime) bounds in Theorems~\ref{mainres} and
\ref{onegenthm}, and Corollary~\ref{repcor}, improve upon even the previous-best 
{\em nonconstructive} bounds of $(2k-1)\chimax$ %\max_{i=1}^k\chi(\mat_i)$ 
for $k$-matroid-intersection coloring, and $\chi(\mat_1)+\chi(\mat_2)$ when $k=2$.
These bounds apply to general matroids, but to our knowledge, no better bounds are known 
for the class of representable matroids. 
We also note that the 
current-best constructive result %(i.e., obtained via a polytime algorithm) 
returns a coloring using 
%$k(k-1)\max_{i=1}^k\chi(\mat_i)$ colors~\cite{ArndtMPSZ26}, 
$2(2k-1)\chimax$ colors~\cite{BercziCCLR26},\footnote{Discovered independently from and concurrently with our work.} again for $k$ general
matroids, and again, no better bounds are known for representable matroids.  

Prior to our work, the only setting where a similar constructive
$1+\sum_{i=1}^k\bigl(\chi(\mat_i)-1\bigr)$ bound on the chromatic number was known, was
%when all matroids, or 
for the setting where all but one of the matroids are partition
matroids~\cite{ArndtMPZ26}.%
\footnote{Of course, this bound also applies when all matroids are
partition matroids; the fact that a simple greedy algorithm achieves this bound in
this setting seems to be a folklore result.}  
%While 
One can replace partition matroids in the input with standard   
combinatorial matroids at the loss of a small $O(1)$-factor in the chromatic
number, because combinatorial matroids can be reduced to partition
matroids with an $O(1)$-factor blow-up in the chromatic
number~\cite{BercziSY21,ImMP21,LeichterMP21}.  
But it is known that such a partition-reduction approach 
{\em cannot} work in general, and {\em even for representable matroids}, because  
there are examples of {\em binary matroids} (i.e., matroids representable over $\F_2$)
where any move to a partition matroid must {\em necessarily} increase the chromatic number 
by a factor depending on $|\gset|$.
Thus, Theorem~\ref{onegenthm} is a strict generalization of the result
of~\cite{ArndtMPZ26} (since partition matroids are representable).

%To our knowledge, this is the first work to use tensor products for developing algorithms   
%for any matroid-optimization problem. An important message, and 

%On a technical front, 
The chief novelty of our work lies in the use of tensor products, which, 
to our knowledge, is the first time that tensor products have been utilized 
for developing algorithms for a matroid-optimization problem. 
Our work illustrates the usefulness of tensor products for matroid-intersection
coloring, and raises the possibility that this could be a fruitful approach
for studying other matroid-optimization problems as well.
%matroid-intersection coloring, and suggests that the same could hold for
%matroid-optimization problems in general. 
%Our work presents a fruitiful new approach for studying matroid-intersection coloring
%based on tensor products, and this may potentially be useful for other
%matroid-optimization problems. %as well. 
%approach for matroid-optimization problems,
(The %usefulness of tensor products was also 
%very recently, 
recent work of~\cite{BercziGILPS26}, who develop a tensor-product
framework for studying some structural properties of matroids is another
demonstration of the usefulness of tensor products.)

\medskip
%On the technical front, 
From a technical perspective, tensor products allow us to focus on a restricted class of 
$b$-colorings of each matroid, namely those corresponding to a collection of
independent sets in the tensor product with the uniform matroid that we call 
{\em independent transversals} (Definition~\ref{indtrans}). These colorings have the very 
useful {\em color-exchange property} 
(Definition~\ref{exchcol}) %which, loosely speaking, 
that, for {\em any} element of the ground set and any matroid $\mat_i$, we can re-color it
to {\em any} color in a %sufficiently large 
palette of at least $b-\bigl(\chi(\mat_i)-1\bigr)$ colors and still obtain a $b$-coloring of
$\mat_i$ belonging to this class. So if we start with a sufficiently large palette of 
$b=1+\sum_{i=1}^k\bigl(\chi(\mat_i)-1\bigr)$ 
colors, letting $\C_i$ denote the class of restricted colorings of matroid $\mat_i$, 
we are assured that for any element, we can re-color it suitably so that the resulting   
coloring remains in $\C_i$ for {\em every} matroid $\mat_i$. Given this, we simply  
iteratively re-color elements to obtain a $b$-coloring of $\mat_1,\ldots,\mat_k$.

%Theorem~\ref{mainres}, when $b=1+\sum_{i=1}^k\bigl(\chi(\mat_i)-1\bigr)$ and we are
%considering the above collection of restricted $b$-colorings in each matroid, this allows
%us to 

\subsection{Other related work}
There is a wealth of literature on matroid-intersection coloring (see~\cite{ArndtMPZ26}
and the references therein); we limit our discussion to work that 
is most related to our work. %results and techniques.

We have already mentioned the state-of-the-art upper bounds on chromatic
number. %matroid-intersection coloring 
Regarding lower bounds, %in terms of absolute bounds, 
the $1+\sum_{i=1}^k\bigl(\chi(\mat_i)-1\bigr)$ absolute bound in Theorem~\ref{mainres} is
{\em tight} even for partition matroids (and hence also representable matroids):
there are instances where all matroids are partition matroids, for which coloring their 
intersection requires this many colors~\cite{AharoniBGK25}. 
%In terms of approximation factor, 
Recall also that there is a $k^{1-\ve}$-factor hardness of approximation for any
$\ve>0$ %it is known that one cannot approximate this problem 
when $k=\poly(|\gset|)$~\cite{ArndtMPZ26}. 
%this follows via a reduction from vertex
%coloring on graphs with maximum degree at most $k-1$. Note that, we obtain a
%$k$-approximation for representable matroids, and the best-known approximation factor for
%general matroids is $k(k-1)$~\cite{ArndtMPSZ26}.

%\subsection{Short Discussion on Tensor Products}

There is some recent work that studies necessary and sufficient conditions for matroids to
admit tensor products with uniform matroids, relying on the notions of common-information
extensions and modular extendability~\cite{BercziEtAl2026}. 
In particular, they show that %it is known
a condition called full-modular extendability is sufficient for a matroid $\mat$ to
admit a tensor product with \emph{every} uniform matroid $U_{a, b}$, 
%for $b \geq a \geq 1$, 
and conversely, $1$-modular extendability is necessary for $\mat$ to admit a tensor
product even with $U_{2,3}$.
%a matroid $M$ to 
%admit a tensor product with \emph{any} $U_{a, b}$ for $b > a > 1$, is necessary
%\cite{BercziEtAl2026}.   

Other notions of matroid products have also been explored in the
literature~\cite{lovasz1977flats,mason1981glueing,lasvergnas1981products,BercziGILMS25}.
%There is also work on different notions of matroid products
%In particular, 
Berczi et al.~\cite{BercziGILMS25} %a recent STOC 2025 paper
define the notion of ``coupling'' of two matroids, which always exists, 
is related to the notion of amalgams in matroid theory~\cite{Oxley2011}, 
and is a relaxation of tensor product; %\cite{berczi2025matroid}. 
in particular, a loopless coupling is a tensor product. 
%\cite{berczi2025matroid}. 
%We note that 
The fact that couplings may in general have loops presents
a barrier to generalizing our results to work with couplings (instead of tensor products),
and thereby apply to all matroids. 
%on tensor products to couplings. \Stephen{I actually
%think this is worth thinking about some after the IPCO deadline, but not a priority for
%now...} 

\section{Preliminaries} \label{prelim}
We use $\R_+$ and $\Z_+$ to denote the set of nonnegative reals and nonnegative integers
respectively. For an integer $n\geq 0$, we use $[n]$ to denote the set
$\{1,\ldots,n\}$, and $\dbrack{n}$ to denote $\{0\}\cup[n]=\{0,1,\ldots,n\}$.

Recall that in an instance of $k$-matroid-intersection coloring, we are given $k$ matroids
$\mat_1,\ldots,\mat_k$ on a common ground set $\gset$. We assume that every input matroid
is loopless, that is $\{e\}$ is independent in $\mat_i$ for every element $e\in\gset$, and
every $i\in[k]$, as otherwise, there is no feasible solution. 
Recall that a $q$-coloring of $\mat_1,\ldots,\mat_k$ is a collection $S_1,\ldots,S_q$ of
$q$ common independent sets whose union is $\gset$. We may assume that the sets in any
such coloring are pairwise disjoint, and unless otherwise noted, we will always
assume this when we refer to a coloring. 
We say that $T_1,\ldots,T_q$ is a {\em partial coloring} of $\mat_1,\ldots,\mat_k$, if the
$T_i$'s are common independent sets but they need not cover $\gset$. Again, we may assume
that the $T_j$'s are pairwise disjoint. 

It will be convenient to describe a partition $S_1,\ldots,S_q$ of $\gset$ (such as a
$q$-coloring) equivalently by a vector $x\in[q]^{\gset}$, where $x_e=j$ encodes that 
$e\in S_j$. We slightly abuse notation and allow empty sets in a partition.
Note that this map bijectively maps partitions into $q$ parts to vectors in
$[q]^{\gset}$.%  
%(Note that $x$ is well defined, since $S_1,\ldots,S_q$ partitions $\gset$, and this map
%(from colorings to vectors) is one-to-one (but {\em not} a bijection).% 
%\begin{comment}
\footnote{For clarity, note that permuting the parts gives rise to a different
partition, and a different corresponding vector.}
%\end{comment}
Similarly, we represent a collection of $q$ pairwise disjoint sets $T_1,\ldots,T_q$ (that
need not cover $\gset$, such as a partial coloring) by a
vector $x\in\dbrack{q}^\gset$, %(recall that $\dbrack{q}=\{0\}\cup[q]$), 
where $x_e=j>0$ indicates that $e\in T_j$, and $x_e=0$ indicates that
$e\notin\bigcup_{j\in[q]}T_j$ (i.e., $e$ is ``uncolored''); again, we allow the $T_j$'s to
be empty.

\paragraph{Matroid basics and tensor products.} % terminology and basic results.}
%Recall that a {\em matroid} is a tuple $\mat=(\gset,\inds)$, where $\gset$ is a 
%finite set and $\inds\sse 2^{\gset}$ satisfies: (i) $\es\in\inds$; (ii) 
%$B\in\inds, A\sse B \Rightarrow A\in\inds$; and (iii) if $A,B\in\inds$, $|A|<|B|$, then
%$\exists e\in B-A$ such that $A\cup\{e\}\in\inds$. If $\mat$ satisfies (i), (ii), we call
%$\mat$ an {\em independence system}. 
%We collect here some basic properties of matroids. %that we utilize.
%The rank function of a matroid $\mat=(\gset,\inds)$ is the function
%$\rk:2^{\gset}\mapsto\Z_+$ given by $\rk(S)=\max\{|I|: I\sse S, I\in\inds\}$. 
Let $\mat=(\gset,\inds)$ be a matroid. 
The chromatic number of $\mat$ is given by the explicit formula
$\chi(\mat)=\max_{S\sse\gset}\ceil{\frac{|S|}{\rk_{\mat}(S)}}$ and can be efficiently
computed~\cite{Edmonds68}. 
%(i.e., the fewest number of independent sets of $\mat$ needed to cover $\gset$)
%
The restriction of $\mat$ to a set $S\sse\gset$ is
the matroid $(S,\inds\cap 2^S)$, denoted $\mat\vert_S$.
The {\em span} of a set $S\sse\gset$, denoted $\spn(S)$, is the unique maximal set
$A\supseteq S$ such that $\rk_{\mat}(A)=\rk_{\mat}(S)$. Equivalently, we have
$\spn(S)=\{e\in\gset: \rk(S\cup\{e\})=\rk(S)\}$. We sometimes say that $S$ spans $T$ to
denote that $T\sse\spn(S)$. We collect the following basic properties of span, which are
easy to show using the equivalent definition of span and submodularity of the rank
function. 

\begin{lemma} \label{spprops}
Let $\mat=(\gset,\inds)$ be a matroid, and $S_1, S_2\sse\gset$.
\begin{flenumerate}
\item %Note that 
%If $S_1$ spans $T_1$ and $S_2$ spans $T_2$, then
%$S_1\cup S_2$ spans $T_1\cup T_2$. 
$\spn(S_1\cup S_2)\supseteq\spn(S_1)\cup\spn(S_2)$.
%(This follows, for instance, from the equivalent definition of span.)   
\item If $\spn(S_1)\supseteq S_2$, then $\spn(S_1)\supseteq\spn(S_2)$.
\end{flenumerate}
\end{lemma}

\begin{proof} %{Lemma~\ref{spprops}}
We first prove the equivalence that $\spn(S)=\{e\in\gset: \rk(S\cup\{e\})=\rk(S)\}$. Let
$A$ be the maximal superset of $S$ such that $\rk(A)=\rk(S)$, and 
$B=\{e\in\gset: \rk(S\cup\{e\})=\rk(S)\}$.  
For $e\in A$, we have $\rk(S\cup\{e\})\leq\rk(A)=\rk(S)$, so $e\in B$. If $e\notin A$,
then $\rk(A\cup\{e\})>\rk(S)=\rk(A)$. So by submodularity of $\rk$, we have
$\rk(S\cup\{e\})-\rk(S)\geq\rk(A\cup\{e\})-\rk(A)>0$, which implies that $e\notin B$. This
shows that $A=B$.

For part (a), consider $e\in\spn(S_1)\cup\spn(S_2)$. Then, by the above equivalence,
$\rk(S_1\cup\{e\})-\rk(S_1)=0$ or $\rk(S_2\cup\{e\}-\rk(S_2)=0$. By submodularity of $\rk$, 
in both cases, we have $\rk(S_1\cup S_2\cup\{e\})-\rk(S_1\cup S_2)\leq 0$, so
$e\in\spn(S_1\cup S_2)$.

For part (b), we have $\spn(S_1)=\spn\bigl(\spn(S_1)\bigr)$, since 
$\spn(S_1)\supseteq S_1$ and $\rk(\spn(S_1))=\rk(S_1)$. 
So $\spn(S_1)=\spn(\spn(S_1)\cup S_2)\supseteq\spn(S_2)$.
\end{proof}

%We say that 
Two
matroids $\mat_1=(\gset_1,\inds_1)$ and $\mat_2=(\gset_2,\inds_2)$ are isomorphic if there
is a bijection $f:\gset_1\mapsto\gset_2$ that preserves independence, that is,
$\inds_2=\bigl\{\{f(e)\}_{e\in S}: S\in\inds_1\}$.
For integers $b\geq a \geq 1$, let $U_{a,b}$ denote the rank-$a$ uniform matroid on $b$
elements.  

\begin{definition}[{\bf Tensor product}] \label{def:tensor_prod}
Let $M_1=(\gset_1,\inds_1)$ and $M_2=(\gset_2,\inds_2)$ be matroids with rank functions
$\rk_1$ and $\rk_2$ respectively.  
A matroid $M$ with ground-set $\gset_1\times\gset_2$ is a {\bf tensor product}
of $M_1$ and $M_2$ if its rank function $\rk$ satisfies 
$\rk(X \times Y)=\rk_1(X)\rk_2(Y)$ for all $X \subseteq \gset_1, Y \subseteq \gset_2$. 
We use %the notation 
$M_1\otimes M_2$ to denote a tensor product of $M_1$ and $M_2$.
\end{definition}

In general, a tensor product of two matroids may not exist, and even if it does exist, it 
may not be unique. Our results utilize tensor products with uniform matroids.
%$U_{a,b}$ (for suitable values of $a,b$).
%In our paper, we use 
We utilize the following properties of a tensor product $\mat\tp U_{a,b}$, which turn out 
to yield an equivalent characterization of this tensor product. 
%It will be convenient to the following equivalent characterization of a
%tensor product of a matroid $M$ with the rank-$a$ uniform matroid on $b$ elements $U_{a,
%  b}$ for $b \geq a \geq 1$. 
This characterization follows from~\cite[Lemma 2.2]{LasVergnas1981}; we
include a short proof in Appendix~\ref{append-prelim} for completeness. 

\begin{lemma}\label{lemma:tens_equiv} \label{tpunifequiv}
Let $\mat=(\gset,\inds)$ be a loopless matroid, and 
%and $U_{a, b}$ be the rank-$a$ uniform matroid on $b$ elements for $b \geq a \geq 1$. 
$N$ be a matroid on the ground set $\gset \times [b]$. Then $N = \mat \otimes U_{a, b}$ iff
\begin{flenumerate}
\item For every $e \in\gset$, the restriction of $N$ to $\{e\} \times [b]$ is isomorphic to $U_{a, b}$.
\item For every $j \in [b]$, the restriction of $N$ to $\gset \times \{j\}$ is isomorphic to $\mat$.
\item For every $Y\subseteq [b]$ with $|Y|\leq a$, the restriction of $N$ to 
$\gset\times Y$ is isomorphic to the $|Y|$-fold direct sum of $\mat$. 
Observe that this generalizes property (b).
%Note that this implies, in particular, that $N\vert_{\gset\times\{j\}}$ is isomorphic to
%$\mat$ for all $j\in[b[$.
\end{flenumerate}
\end{lemma}

\paragraph{Representable matroids.}
One well-known setting where a tensor product $\mat\tp U_{a,b}$ exists is when $\mat$ is
representable over a field. We briefly discuss representable matroids, and state this
result as Lemma~\ref{tpunif}.
A matroid $\mat= (\gset,\inds)$ is {\em representable over a field $\F$}
if there exists a matrix $A\in\mathbb{F}^{m \times E}$ for some integer $m \geq 1$ such
that $I \in \mathcal{I}$ if and only if the columns of $A$ corresponding to $I$ are
linearly independent.
We say that $\mat$ is representable, or a {\em linear matroid}, if it is representable
over some field~\cite{Oxley2011}. %\Stephen{Include short proofs in the appendix of these standard facts?}

\begin{numclaim}[see, e.g.,~\cite{Oxley2011}]\label{lemma:vand} \label{unifrep}
$U_{a, b}$ is representable over any field $\mathbb{F}$ with at least $b$ elements.
\end{numclaim}

\begin{proof} %{Claim~\ref{unifrep}}
Let $t_1, t_2, \dots, t_b$ be $b$ distinct elements of $\mathbb{F}$, and let 
$A\in\mathbb{F}^{a \times b}$ be the transpose of the Vandermonde matrix, 
with entries $A_{ij}=t_j^{i-1}$ for all $i \in [a], j \in [b]$. 
Clearly $\rank(A) \leq a$, because $A$ has $a$ rows. 
%Further, for the subset of $a$ columns 
Let $S = \{t_1, t_2, \dots, t_a\}$. 
We argue that the columns of $A$ corresponding to entries in $S$ are linearly
independent. The submatrix of $A$ whose columns are indexed by $S$
is 
{\setlength{\arraycolsep}{5pt}
\[
A_S =
\begin{pmatrix}
1         & 1         & \cdots & 1         \\
t_1       & t_2       & \cdots & t_a       \\
t_1^2     & t_2^2     & \cdots & t_a^2     \\
\vdots    & \vdots    & \ddots & \vdots    \\
t_1^{a-1} & t_2^{a-1} & \cdots & t_a^{a-1}
\end{pmatrix}.
\]}

The rows of are linearly independent, because otherwise there exists a nonzero polynomial
$p(x) = c_0 + c_1x+ \dots + c_{a-1}x^{a-1}$ with degree $a-1$ and $a$ distinct roots $t_1,
t_2, \dots, t_a$, contradicting the factor theorem. Thus the columns are linearly
independent, because $A_S$ is a square matrix. By symmetry, every collection $S$ of $a$
columns of $A$ is linearly independent. Thus $A$ is a matrix representation of 
$U_{a, b}$. 
\end{proof}

\begin{definition}
Let $A=(a_{ij})_{i\in[p],j\in[q]}\in \mathbb{F}^{p \times q}$ and $B \in \mathbb{F}^{m \times n}$
be matrices over a common field $\mathbb{F}$.
The tensor product of $A$ and $B$ is the block matrix
{\setlength{\arraycolsep}{5pt}
\[
A \otimes B =
\begin{pmatrix}
a_{11}B & a_{12}B & \cdots & a_{1q}B \\
a_{21}B & a_{22}B & \cdots & a_{2q}B \\
\vdots  & \vdots  & \ddots & \vdots  \\
a_{p1}B & a_{p2}B & \cdots & a_{pq}B
\end{pmatrix}.
\]}
\end{definition}

\begin{fact}\label{fact:tens_is_tens} \label{reptensprod}
%\Stephen{Add citation}
If $\mat_1, \mat_2$ are matroids representable over a common field $\mathbb{F}$ with
matrix representations $A, B$, respectively, then the matroid with representation
matrix $A \otimes B$ is a tensor product of $\mat_1$ and $\mat_2$.
\end{fact}

\begin{definition}
A field $\bbK$ is an {\em extension} of field $\mathbb{F}$ if $\F$ is a
subfield of $K$; that is, $\F\sse\bbK$ and $\F$ inherits its field operations from
$\bbK$. The pair of fields is called a field extension and denoted $\bbK/\F$.
\end{definition}

\begin{fact}[see, e.g.,~\cite{Shoup2009}] \label{extfact}
A finite field $\mathbb{F}$ over $q$ elements has an extension $\mathbb{K}$ over $q^j$
elements, for any integer $j\geq 1$. Moreover, if the field operations over $\F$ can be
performed in time $T$, then the field operations over $\bbK$ can be performed in
$\poly(T,j)$ time.
\end{fact}
%operations over $\F$ can be performed in time $T$. %$\poly(|\gset|,b)$ time.
%there is a polynomial-time algorithm to compute a matroid $N = M \otimes U_{a, b}$ with a
%polynomial-time independence oracle. 

\begin{lemma} \label{tpunif}
Let $\mat=(\gset,\inds)$ be a representable matroid over field $\F$ with an
explicit matrix representation $A\in \mathbb{F}^{m \times\gset}$.  
Suppose that field operations over $\F$ can be performed in time $T$. 
%and positive integer $m \geq 1$. Let $U_{a, b}$ be the
%rank-$a$ uniform matroid on $b$ elements for positive integers $b \geq a \geq 1$. 
Then for any integers $b\geq a\geq 1$, a tensor product $N=\mat\tp U_{a,b}$ exists, and
can be specified by a $\poly(|\gset|,m,b,T)$-time independence oracle. 
%$\poly(|\gset|,b)$ time.
%there is a polynomial-time algorithm to compute a matroid $N = M \otimes U_{a, b}$ with a
%polynomial-time independence oracle. 
\end{lemma}

\begin{proof} %{Lemma~\ref{tpunif}}
Let $\mathbb{K}$ be an extension of $\mathbb{F}$ with at least $b$ elements; if $\F$ has
at least $b$ elements, then simply take $\bbK=\F$. By Fact~\ref{extfact}, if $\F$ is a
finite field with $q$ elements, we can take $\bbK$ such that $\bbK$ has 
$q^{\ceil{\log_q b}}$ elements; also if field operations over $\F$ take
time $T$, then field operations over $\bbK$ take $\poly(T,\ceil{\log_q b})$ time.
%$|\mathbb{K}|
%\geq b$ (if $|\mathbb{F}| \geq b$, then $\mathbb{K} = \mathbb{F}$ suffices). 

Viewing $A$ as a matrix in $\mathbb{K}^{m \times\gset}$ gives a matrix representation of  
$\mat$ over $\bbK$. Also, $U_{a, b}$ has a matrix representation 
$B \in \mathbb{K}^{a \times b}$ by Lemma \ref{lemma:vand}.   
%Let $P$ be the matroid 
Then the matroid $N$ with representation matrix $A \otimes B$ is a tensor product  
$\mat\tp U_{a,b}$. 
%Then $P = M \otimes U_{a, b}$ via Fact \ref{fact:tens_is_tens}. 

Checking linear dependence of a subset of columns of $A\otimes B$ can be done in 
$\poly(|\gset|,m,b,T)$ time given that we explicitly know the matrix $A\otimes B$, and
that field operations over $\bbK$ can be performed in $\poly(T,\ceil{\log_q b})$ time.
%Further, this construction is polynomial time, and we have a
%polynomial-time independence oracle for $P = M \otimes U_{a, b}$, under the standard
%assumption that exact field arithmetic and zero tests take constant (or polynomial) time. 
\end{proof}

\section{Coloring via tensor products with uniform matroids}
\label{tpsec}
In Section~\ref{tpalgsec}, we describe the algorithm leading to Theorem~\ref{mainres}, which
leverages tensor products with uniform matroids in a novel fashion. In
Section~\ref{abstraction}, with an eye towards generalizing the result to the setting
where we have one additional general matroid, we re-cast this algorithm in more abstract
terms by isolating certain key properties that encapsulate the design and analysis of
this algorithm. 
%underlying the algorithm and its analysis, 
In Section~\ref{onegen}, we exploit this abstraction (and suitable insights
from~\cite{ArndtMPZ26})  
to seamlessly extend our guarantees to the setting where we have one additional general
matroid, %and all other matroids being representable, 
thereby proving Theorem~\ref{onegenthm}.

\subsection{The algorithm} \label{tpalgsec} \label{sec:micp_tp}
Recall that we are given as input $k$ matroids $\mat_1,\mat_2,\ldots,\mat_k$ on a common
ground set $\gset$ such that a tensor product $\mat_i \otimes U_{\chi(\mat_i),b}$ exists 
for all $i\in[k]$, where $b=1+\sum_{i=1}^k \left(\chi(\mat_i)-1\right)$. 

%Our algorithm is simple. 
We work with a special type of coloring of $\mat_i$ that corresponds to
a structure in the tensor product with the uniform matroid that we call an 
{\em independent transversal}.

\begin{definition} \label{indtrans}
Let $\mat$ be a matroid, and $d\geq a\geq 1$ be integers.
An \textbf{independent transversal} of a tensor product $N=\mat\otimes U_{a,d}$ 
%for some matroid $M$ and $b \geq a \geq 1$ 
is an independent set $S$ of $N$ such that for every element $e \in\gset(\mat)$, there is
exactly one index $j\in[d]$ for which $(e,j) \in S$.  
\end{definition}

Observe the following simple relationships between independent transversals of 
$\mat\tp U_{a,d}$ and colorings of $\mat$.
\begin{flenumerate}[label=P\arabic*., ref=P\arabic*]
\item %Observe that 
An independent transversal $S$ of $\mat\tp U_{a,d}$ yields a
$d$-coloring of $\mat$, where $S_j:=\{e\in\gset(\mat): (e,j)\in S\}$ is the set of
elements assigned color $j$, for every $j\in[d]$ (we could have $S_j=\es$ for some
$j$). This is because $\mat\tp U_{a,d}$ 
restricted to $\gset(\mat)\times\{j\}$ is isomorphic to $\mat$ for all $j\in[d]$
(Lemma~\ref{tpunifequiv} (b)). \label{ittocol}

\item 
%\footnote{The converse does not hold: an arbitrary $d$-coloring of $\mat$ need not
%translate to an independent traversal of $\mat\tp U_{a,d}$. However, 
As a partial converse, if $T_1,\ldots,T_a$ is an $a$-coloring of $\mat$, then
$\bigcup_{j\in[a]}\bigl(T_j\times\{j\}\bigr)$ is an independent traversal of $\mat\tp U_{a,d}$, 
due to Lemma~\ref{tpunifequiv} (c). \label{coltoit}
\end{flenumerate}

Let $N_i=\mat_i\tp U_{\chi(\mat_i),b}$ for all $i\in[k]$.
%We utilize the tensor products with uniform matroids to maintain, for each matroid
%$\mat_i$, 
Our algorithm maintains, for each matroid $\mat_i$, (a coloring corresponding to) an
independent transversal of $N_i$. %Initially (step~\ref{init}), 
%we obtain an independent transversal of $N_i$ by simply 
We begin (step~\ref{alginit}) by computing a $\chi(\mat_i)$-coloring of $\mat_i$, 
which yields an independent transversal of $N_i$ due to~\ref{coltoit}. %for all $i\in[k]$.
If the colorings for the different $\mat_i$ matroids agree in their coloring
of all elements---i.e., every element is assigned the same color in the
coloring of every matroid---then this would yield a coloring of $\mat_1,\ldots,\mat_k$.
Of course, this need not happen.
%an element $e$ could be colored $j$ in the coloring of one matroid, 
%and colored $j'\neq j$ in some other matroid's coloring. 
So as the algorithm proceeds, we iteratively pick an element $f$ where the colorings
disagree, find a suitable color $j\in[b]$, and {\em fix} $f$'s color to $j$ in the
colorings of {\em all} matroids (steps~\ref{algcolor}, \ref{algfix}). Crucially, using
properties of tensor products and the structure of independent transversals, we argue that
this step is well defined (Lemma~\ref{iterwelldef}); that is, one can {\em always} re-color
$f$ to some common color in the colorings of all matroids, while maintaining the property
that, for all $i\in[k]$, the updated coloring of $\mat_i$ continues to map to an 
independent transversal of $N_i$.  

%\vspace*{-1ex}
%\renewcommand{\thealgorithm}{}
\begin{algorithm}
{\small
\caption{\hfill \textnormal{// algorithm based on tensor products}
\label{tpalg}}
\begin{algorithmic}[1]
\Require Matroids $\mat_i=(\gset,\inds_i)$, $i\in [k]$ such that 
$\mat_i\tp U_{\chi(\mat_i),b}$ exists for all $i\in[k]$, where $b=1+\sum_{i=1}^k (\chi(\mat_i) - 1)$
%each matroid $M_i$ has an efficiently computable tensor product $M_i \otimes U_{a, b}$ for
%all $b \geq a \geq 1$. 

\Ensure A $b$-coloring of $\mat_1\ldots,\mat_k$

\State Let $N_i=\mat_i\tp U_{\chi(\mat_i),b}$, and $\chi_i=\chi(\mat_i)$ for all $i\in[k]$. 

\ForAll{$i\in[k]$}
\State Compute a $\chi_i$-coloring $S^{(i)}_1,\ldots,S^{(i)}_{\chi_i}$
of $\mat_i$, and set $S^{(i)}:=\bigcup_{j=1}^{\chi_i}\bigl(S^{(i)}_j\times\{j\}\bigr)$,
which is an independent transversal of $N_i$. \label{alginit}

\State Let $x^{(i)}\in[b]^{\gset}$ be the vector encoding the coloring
$S^{(i)}_1,\ldots,S^{(i)}_{\chi_i}$, i.e., $x^{(i)}_e=j$ iff $e\in S^{(i)}_j$.
\EndFor

\State Let $F=\{e\in\gset: x^{(1)}_e=x^{(2)}_e=\ldots=x^{(k)}_e\}$.

\Statex 
\LeftComment{We maintain the invariant that $S^{(i)}$ is an independent transversal of $N_i$
for all $i\in[k]$.}

\While{$F\neq \gset$}
\State Pick some $f\in \gset-F$. Find a ``color'' $j\in[b]$ such that 
$T^{(i)}=\bigl(S^{(i)}-\{f\}\times[b]\bigr)\cup\{(f,j)\}$ is an independent transversal of
$N_i$ for all $i\in[k]$. (We show in Lemma~\ref{iterwelldef} that such a color exists.)
\label{algcolor}
\State For all $i\in[k]$, 
update $S^{(i)}\assign T^{(i)}$, and $x^{(i)}$ to be the vector where $x^{(i)}_f=j$, and
all other coordinates of $x^{(i)}$ are unchanged. \label{algfix}
\State Update $F\assign\{e\in\gset: x^{(1)}_e=x^{(2)}_e=\ldots=x^{(k)}_e\}$.
\Comment{Note that $f\in F$.}
\EndWhile

\Statex \LeftComment{At this point $S^{(1)}=\ldots=S^{(k)}$ and $x^{(1)}=\ldots=x^{(k)}$.}
\State \Return the coloring corresponding to $S^{(1)}$.
\end{algorithmic}
}
\end{algorithm}
%\renewcommand{\thealgorithm}{\arabic{algorithm}}

%\vspace*{-1ex}
%\subsection{Analysis}
\paragraph{Analysis.}
For the analysis, we only need to show that step~\ref{algcolor} is well defined.

\begin{lemma} %[Iteration]
\label{lemma:iter} \label{iterwelldef}
Step~\ref{algcolor} is well defined: for any $f\in\gset-F$, there is some $j\in[b]$ such
that $T^{(i)}=\bigl(S^{(i)}-\{f\}\times[b]\bigr)\cup\{(f,j)\}$ is an independent transversal of
$N_i$ for all $i\in[k]$.
%In the description of an iteraiton, let $e \in E$ be an element such that $(e, j) \notin
%I$ for all $j \in [\alpha]$. Then there exists a tuple $(e, j)$ which is not spanned by
%$I_i \setminus F_e$ for all $i \in [k]$. 
\end{lemma}

\begin{proofbox}
Fix $i\in[k]$.
Recall that $N_i=\mat_i\tp U_{\chi_i,b}$, and $S^{(i)}$ is an independent traversal of
$N_i$.  
Define $A^{(i)}=S^{(i)}-\{f\}\times[b]$. We claim that $A^{(i)}$ spans at most $\chi_i-1$
elements of $\{f\}\times[b]$ in the matroid $N_i$. We prove this shortly, but note that
this implies the lemma: since $b>\sum_{\ell=1}^k(\chi_\ell-1)$, it follows that there is some 
$j\in[b]$ such that $(f,j)\notin\spn_{N_\ell}A^{(\ell)}$ for all $\ell\in[k]$. Hence,
$A^{(\ell)}\cup\{(f,j)\}$ is $N_\ell$-independent, and hence an independent traversal of
$N_\ell$, for all $\ell\in[k]$.

We now prove the claim. Let $Y_i\sse[b]$ be such that $A^{(i)}$ spans the set 
$\{f\}\times Y_i$ in $N_i$. If $|Y_i|\geq\chi_i$, then since $N_i$ restricted to
$\{f\}\times[b]$ is isomorphic to $U_{\chi_i,b}$ (by Lemma~\ref{tpunifequiv} (a)), we
obtain that $\{f\}\times Y_i$ spans 
$\{f\}\times[b]$ in $N_i$. But then $A^{(i)}$ spans $\{f\}\times[b]$ (by
Lemma~\ref{spprops} (b)). This is a contradiction since $S^{(i)}$ is independent in $N_i$,
and $S^{(i)}-A^{(i)}$ contains an element of $\{f\}\times[b]$.
%is a strict superset of
%$A^{(i)}$ that is independent in $N_i$ and $S^{(i)}-A^{(i)}\sse\{f\}\times[b]$.
\end{proofbox}

\begin{proofof}{Theorem~\ref{mainres} and Corollary~\ref{repcor}}
By Lemma~\ref{iterwelldef}, Algorithm~\ref{tpalg} is well-defined, and hence terminates
with a common independent transversal of $N_i$ for all $i\in[k]$. 
This yields a $b$-coloring of $\mat_1,\ldots,\mat_k$ (due to~\ref{ittocol}). 
For the polynomial-time guarantee, note
that finding a suitable color for element $f$ in step~\ref{algcolor} requires at most
$b\leq k|\gset|$ calls to an independence oracle for $N_i$, for all $i\in[k]$. 
%Also $b\leq k|\gset|$.
Thus, each iteration of the algorithm runs in polytime, and the algorithm terminates in
polytime. 

Corollary~\ref{repcor} follows because by Lemma~\ref{tpunif}, for each $i\in[k]$, we
can obtain a polytime independence oracle for $N_i$ given the representation of $\mat_i$. 
\end{proofof}

\begin{remark} \label{tpalgremk}
%Observe that 
Algorithm~\ref{tpalg} actually yields an algorithmic proof of  
the following more-general statement: given independent transversals $S^{(i)}$ of $N_i$
for all $i\in[k]$, %and let $F$, defined as in step~\ref{agreeset}, denote all the elements
%that are assigned the same color in (the colorings corresponding to) all these
%transversals. Then, there exists 
there exists a common independent transversal that contains $\bigcap_{i=1}^k S^{(i)}$.
%i.e., the colors of elements for which the colorings corresponding to the $S^{(i)}$'s
%agree, do not change. 
This follows because one can simply initialize the algorithm with
the $S^{(i)}$ transversals.
%We note that 

%\begin{comment}
We can utilize Lemma~\ref{iterwelldef} (the main ``engine'' of
Algorithm~\ref{tpalg}) somewhat-more directly to give another succinct proof of this 
statement. Pick independent transversals $Z^{(i)}$ for all $i\in[k]$ 
maximizing $\bigl|\bigcap_{i=1}^kZ^{(i)}\bigr|$ subject to 
$\bigcap_{i=1}^kZ^{(i)}\supseteq\bigcap_{i=1}^kS^{(i)}$. 
%and $Z^{(1)},\ldots,Z^{(k)}$
%maximizes the number of
%elements on which the corresponding colorings agree. 
If there is some element $f$ on which the colorings corresponding to the $Z^{(i)}$'s do
not agree, i.e.. $\bigl(\{f\}\times [b]\bigr)\cap\bigl(\bigcap_{i=1}^kZ^{(i)}\bigr)=\es$,
then by Lemma~\ref{iterwelldef}, one can move to independent 
transversals on which the colorings {\em additionally} agree on $f$, yielding a
contradiction to the choice of $Z^{(1)},\ldots,Z^{(k)}$. 
%Thus, the $Z^{(i)}$'s must agree
%in their coloring of all elements, 
So we must have $Z^{(1)}=\ldots=Z^{(k)}$.
%\end{comment}
\begin{comment}
This is in essence what we do in the analysis of Algorithm~\ref{tpalg}, but 
this direct proof may be illuminating. Among all collections $T^{(1)},\ldots,T^{(k)}$,
where $T^{(i)}$ is an independent transversal of $N_i$ for all $i\in[k]$, and
$\bigcap_{i=1}^kT^{(i)}\supseteq\bigcap_{i=1}^kS^{(i)}$, pick one that has the maximum
value of $|\bigcap_{i=1}^kT^{(i)}|$. Let $Z^{(1)},\ldots,Z^{(k)}$ be this transversal, and
let $F=\bigl\{e\in\gset: \exists j\in[b]\ \text{s.t.}\ (e,j)\in\bigcap_{i\in[k]}Z^{(i)}\bigr\}$
If $|F|=|\gset|$, then $Z^{(1)}=\ldots=Z^{(k)}$ and we are done. Otherwise, choose some
$f\in\gset-F$. Then, Lemma~\ref{iterwelldef} shows that we can find some $j\in[b]$ such
that $T^{(i)}=\bigl(Z^{(i)}-\{f\}\times[b]\bigr)\cup\{(f,j)\}$ is an independent
transversal of $N_i$, for all $i\in[k]$. But $\bigl|\bigcap_{i=1}^kT^{(i)}\bigr|>|F|$,
which yields a contradiction.
\end{comment}
\end{remark}

\subsection{An abstract view of Algorithm~\ref{tpalg} via exchangeable colorings} \label{abstraction}
%\section{Exchangeable Colorings}
%\textcolor{blue}{Swamy: In the middle of restructuring}
We now abstract away the ideas underlying  Algorithm~\ref{tpalg}
by encapsulating the key properties of tensor products and independent transversals using a 
notion we introduce that we call the {\em color-exchange property} 
%{\em exchangeable colorings}
(Definition~\ref{exchcol}). 
\begin{comment}
While Algorithm~\ref{tpalg} can be rephrased in terms of this
abstraction (see Theorem~\ref{absthm}), our chief reason for coming up with this
abstraction is that, %more significantly, 
\end{comment}
This %abstract view %will be particularly useful in
will allow us in Section~\ref{onegen} to extend our results to the setting where we have
one additional general matroid in a relatively seamless fashion.
%Section~\ref{onegen}, where we exploit this 

\begin{definition}[Color-exchange property] \label{exchcol}
%s.t. $\C \neq \emptyset$ 
Let $\C \subseteq [b]^{\gset}$ be non-empty. 
We say that $\C$ has the {\boldmath\bf $(b,d)$-color-exchange property} if for every vector 
$x\in \C$ and every element $f\in\gset$, there exist at least $b-d$ indices in $[b]$ such 
that changing $x_f$ to any one of these indices and leaving $x_e$ unchanged for all
$e\in\gset-\{f\}$, still yields a vector in $\C$.  
\end{definition}

When $\C$ corresponds to a collection of $b$-colorings, the $(b,d)$-color-exchange
property is thus saying that, for any element $f$, we can re-color $f$ to any color in a
palette of at least $b-d$ colors, and still obtain a coloring in $\C$.  
To provide some intuition, we observe below that if $\mat\tp U_{\chi(\mat),b}$ exists for a
matroid $\mat$, and $\C$ is the set of vectors encoding colorings corresponding to 
independent transversals of this tensor product, then $\C$ satisfies the
$\bigl(b,\chi(\mat)-1\bigr)$-exchange property.
This follows by simply rephrasing the argument in Lemma~\ref{iterwelldef} in terms of the
color-exchange property. 

\begin{lemma}\label{lemma:tp_CE} \label{tptoce}
Let $\mat=(\gset,\inds)$ be a matroid. %Let $\chi=\chi(\mat)$ and 
Suppose that 
$N=\mat\tp U_{\chi(\mat),b}$ exists for some $b \geq \chi(\mat)$. 
Let 
$\C=\bigl\{x\in[b]^{\gset}: \bigcup_{e\in\gset}\{(e,x_e)\}\text{ is an independent transversal of }N\bigr\}$.
%be a positive integer. For a coloring $c \in [b]^E$, let $I(c) = \{(e, j) \in E \times
%[b]: c_e = j\}$. If $N = M \otimes U_{\chi(M), b}$ exists, then $\C = \{c \in [b]^E : I(c)
%\text{ is an independent transversal of } N\}$ 
Then $\C$ has the $\bigl(b,\chi(\mat)-1\bigr)$-color-exchange property. 
\end{lemma}

\begin{proof} %{Lemma~\ref{tptoce}}
%This follows essentially from 
We rephrase the argument in Lemma~\ref{iterwelldef} %which we rephrase
suitably in terms of the color-exchange property. Let $\chi=\chi(\mat)$.

First, note that $\C \neq \emptyset$, since by property~\ref{coltoit}, any $\chi$-coloring 
of $\mat$ translates to an independent transversal of $N$.  
Now take any $x\in\C$, and let $S=\bigl\{(e,x_e): e\in\gset\bigr\}$, which is an independent
transversal of $N$ (by definition). Consider any $f\in\gset$. As argued in
Lemma~\ref{iterwelldef}, $A=S-\{f\}\times[b]$ spans at most $\chi-1$ elements of
$\{f\}\times[b]$ in $N$. Let $Y=\{j\in[b]: (f,j)\notin\spn_N(A)\}$. We have
$|Y|\geq b-(\chi-1)$. For any $j\in Y$, we have that $A\cup\{(f,j)\}$ is independent in
$N$; so the vector $x'$ encoding the coloring corresponding to $A\cup\{(f,j)\}$ lies in $\C$
and we have $x'_e=x_e$ for all $e\in\gset-\{f\}$. Hence, $\C$ has the
$(b,\chi-1)$-color-exchange property.
\end{proof}

As another illustrative example, we note that the set of vectors encoding colorings of a
partition matroid $\mat$ (where the parts have capacity $1$) satisfies the
$\bigl(b,\chi(\mat)-1\bigr)$-color-exchange property when $b\geq\chi(\mat)$.

\begin{numclaim} \label{parttoce}
Let $\mat=(\gset,\inds)$ be a partition matroid, where the parts have capacity $1$. 
Let $b\geq\chi(\mat)$, and $\C\sse[b]^{\gset}$ be the set of vectors encoding
$b$-colorings of $\mat$. 
Then $\C$ has the $\bigl(b,\chi(\mat)-1\bigr)$-color-exchange property. 
\end{numclaim}

\begin{proof} %{Claim~\ref{parttoce}}
Let $P_1,\ldots,P_\ell$ denote the parts defining $\mat$. Then we have that
$\chi(\mat)=\max_{j\in[\ell]}|P_j|$. We know that $\C\neq\es$ since
$b\geq\chi(\mat)$. Consider any $x\in\C$ and any $f\in\gset$. Let $f$ belong to part
$P\in\{P_1,\ldots,P_\ell\}$. Then, $f$ cannot be assigned 
color $j\in[b]$ iff there is some element $e\in P-\{f\}$  
%$e$ lies in the same part, 
with $x_e=j$. There are at most $|P|-1\leq\chi(\mat)-1$ such elements, so there
are at least $b-(\chi(\mat)-1)$ colors that $f$ can be assigned, while maintaining a
coloring of $\mat$.
\end{proof}

We next argue that %Algorithm~\ref{tpalg} and its analysis can be re-cast in terms of the
%color-exchange property suffices to capture the workings of 
%That is, 
we can abstract away tensor products and independent transversals in
Algorithm~\ref{tpalg}, and rephrase everything in terms of the color-exchange property.  

\begin{theorem} \label{absthm}
%Let $\mat_1,\ldots,\mat_k$ be matroids on a common ground set. 
Let $b$, $d_1,\ldots,d_k$ be positive integers such that $b>\sum_{i=1}^kd_i$.
Suppose that for all $i\in[k]$, we have a non-empty set $\C_i\sse[b]^{\gset}$ of
vectors %(encoding a collection of colorings of $\mat_i$) 
such that $\C_i$ has the  
$(b,d_i)$-color-exchange property. Then, $\bigcap_{i=1}^k\C_i\neq\es$, and 
$\bigcap_{i=1}^k\C_i$ has the $\bigl(b,\sum_{i=1}^kd_i\bigr)$-color-exchange
property.  

Moreover, we can efficiently find a vector in $\bigcap_{i=1}^k\C_i$, 
%and hence, a $b$-coloring of $\mat_1,\ldots,\mat_k$, 
provided that for all $i\in[k]$, we can
efficiently find a vector in $\C_i$, and have an efficient membership
oracle for $\C_i$.  
%for all $i\in[k]$. 
%and the $d_i$-color-exchange property for $(\mat_i,\C_i,b)$ is polytime
%verifiable. 
\end{theorem}

\begin{proofbox}
We produce a vector in $\C_{\mint}:=\bigcap_{i=1}^k\C_i$ by restating Algorithm~\ref{tpalg}
suitably. We start with vectors $x^{(i)}\in\C_i$ for all $i\in[k]$. 
Let $F=\{e\in\gset: x^{(1)}_e=\ldots=x^{(k)}_e\}$. If $F=\gset$, we are done. Otherwise,
pick some $f\in\gset-F$. Since $\C_i$ satisfies the $(b,d_i)$-color-exchange property for
all $i\in[k]$, there are at least $b-\sum_{i=1}^kd_i>0$ indices $j\in[b]$ such that, for
all $i\in[k]$, updating $x^{(i)}_f=j$ and leaving the other $x^{(i)}_e$'s unchanged, still
yields a vector in $\C_i$. Continuing in this fashion, we terminate in at most $|\gset|$
iterations, with $F=\gset$, which means that we have a vector in $\bigcap_{i=1}^k\C_i$.
%
%Moreover, the argument above 
This argument also shows that if $y\in\C_{\mint}$, then for any
$f\in\gset$, there are $b-\sum_{i=1}^kd_i$ indices such that, updating $y_f$ to any one of
these indices still yields a  
vector in $\C_{\mint}$. Thus, $\C_{\mint}$ has the
$\bigl(b,\sum_{i=1}^kd_i\bigr)$-color-exchange property.

For the polytime guarantee, the initialization takes polytime due to the first assumption. 
To implement an iteration, we need to make at most $b$ calls to a membership oracle for
$\C_i$, for all $i\in[k]$, which also takes polynomial time. 
\end{proofbox}

Theorem~\ref{absthm} generalizes Theorem~\ref{mainres} due to Lemma~\ref{tptoce}:
%we recover Theorem~\ref{mainres} by 
we take $\C_i$ to be the vectors encoding
colorings corresponding to independent transversals of the tensor product 
$\mat_i\tp U_{\chi(\mat_i),b}$, where $b=1+\sum_{i=1}^k\bigl(\chi(\mat_i)-1\bigr)$.
%The following result generalizes Theorem~\ref{mainres}, due to Lemma~\ref{tptoce}.
We also obtain here %in this setting 
that the set of vectors corresponding to 
{\em common independent transversals} of 
$\mat_1\tp U_{\chi(\mat_1),b},\ldots,\mat_k\tp U_{\chi(\mat_k),b}$ has the 
$\bigl(b,\sum_{i=1}^k(\chi(\mat_i)-1)\bigr)$-color-exchange property.

\section{Coloring with one additional general matroid} \label{gensec} \label{onegen}
We now consider the setting where we have one general matroid, and $k-1$ other matroids
that admit tensor products with uniform matroids. We work in fact with the abstraction
discussed in Section~\ref{abstraction}: instead of this tensor-product requirement,
we assume that we are given $k-1$ subsets of $[b]^{\gset}$ (e.g., encoding classes of 
$b$-colorings in $k-1$ matroids) that satisfy the color-exchange property
(Definition~\ref{exchcol}), for suitably chosen parameters. We prove the following result.  

\begin{theorem}\label{thm:main_gm_CE} \label{onegenabs}
Let $\mat_1 = (\gset,\inds_1)$ be an arbitrary matroid.
Let $b$, $d_1,\ldots,d_k$ be positive integers such that 
$d_1 \geq \chi(\mat_1)-1$ and $b>\sum_{i=1}^kd_i$. 
%Suppose that we have an arbitrary matroid 
Suppose that for all $i = 2, 3, \dots, k$, we have a non-empty set $\C_i\sse[b]^{\gset}$
of vectors %(encoding a collection of colorings of $\mat_i$) 
such that $\C_i$ has the  
$(b,d_i)$-color-exchange property. Then there exists $x \in [b]^{\gset}$, encoding a
$b$-coloring of $\mat_1$, such that $x \in \bigcap_{i=2}^k\C_i$.

Moreover, we can efficiently find such a vector, provided that we have a polytime
independence oracle for $M_1$, and for all $i = 2, 3, \dots, k$, we can efficiently find
some vector in $\C_i$ \nolinebreak
\mbox{and we have an efficient membership oracle for $\C_i$.} 
\end{theorem}

%Combining this with Lemma~\ref{tptoce}, we obtain that 
Theorem~\ref{onegenabs} yields Theorem~\ref{onegenthm} as a corollary, by taking
$b=1+\sum_{i=1}^k\bigl(\chi(\mat_i)-1\bigr)$, $d_1=\chi(\mat_1)-1$, since
by Lemma~\ref{tptoce}, we know that if $\mat_i\tp U_{\chi(\mat_i),b}$ exists, then the set
$\C_i$ of vectors encoding independent transversals of $\mat_i\tp U_{\chi(\mat_i),b}$
satisfies the $\bigl(b,\chi(\mat_i)-1\bigr)$-color exchange property.
%
\begin{comment}
Note that Theorem \ref{thm:main_gm_CE} also yields the main theorem in \cite{ArndtMPZ2026}
as a corollary, which shows that a general matroid and $k-1$ partition matroids can be
efficiently colored using $1+\sum_{i=1}^k\left(\chi(M_i)-1\right)$ colors, because the set
of $b$-colorings of a partition matroid $M$ has the $(b, \chi(M)-1)$-color-exchange
property for $b \geq \chi(M)$ (Claim \ref{parttoce}). 
%for all  $i=2,\ldots,k$, then we  
We describe and analyze the algorithm leading to Theorem~\ref{onegenabs} in
Section~\ref{subsec:gm_alg}.
\end{comment}

%\begin{comment}
%\medskip
In Section~\ref{subsec:gm_prelim}, we collect some key definitions from~\cite{ArndtMPZ2026}
that our algorithm crucially relies on. 
%uses heavily. 
In Section~\ref{subsec:gm_alg}, we describe and analyze the algorithm leading to 
%the proof of 
Theorem~\ref{onegenabs}.
%our algorithm for finding a coloring $c$ of a matroid $M_1 = (\gset, \I_1)$ which is also in
%non-empty sets $\C_2, \C_3, \dots, \C_k \subseteq [b]^{\gset}$ with the color-exchange
%property (for suitably chosen parameters). In Section \ref{subsec:gm_analysis}, we analyze
%the algorithm, and prove Theorem \ref{thm:main_gm_CE}. 
%\end{comment}

\subsection{Preliminaries from \cite{ArndtMPZ2026}}
\label{subsec:gm_prelim}
%Leveraging insights from~\cite{ArndtMPZ26} and Section~\ref{abstraction}, 
%Our algorithm 
%In Section~\ref{subsec:gm_prelim}, 
%We collect some key definitions from~\cite{ArndtMPZ2026}
%that our algorithm %presented in Section~\ref{subsec:gm_alg} 
%crucially relies on. 
%uses heavily. 
%In Section~\ref{subsec:gm_alg}, we describe and analyze the algorithm leading to 
%the proof of 
%Theorem~\ref{onegenabs}.
%
We work with vectors encoding partial colorings, which get iteratively completed to (full) 
colorings. The well-known {\em Edmonds digraph} enables
one to expand a partial coloring of one matroid to a larger partial coloring. 
%We work with vectors encoding partial colorings, and %it will be convenient to
We introduce some notation to help describe this digraph succinctly.
%The following notation will be 
%
Let $x\in\dbrack{b}^{\gset}$ encode a partial coloring. 
%Define $U:=\{e\in\gset: x_e=0\}$, which are the elements not colored under $x$.  
For an element $e\in\gset$ and color $j\in[b]$, let $x_{e\assign j}$ denote the vector
where we set $x_e=j$, and leave all other coordinates of $x$ unchanged; this corresponds
to assigning the color $j$ to $e$. 
For elements $f,e\in\gset$, let $x_{e\assign f}$ denote the vector
$x'\in\dbrack{b}^{\gset}$, where $x'_e=x_f$, $x'_f=0$, and $x'_g=x_g$ for all other
elements $g\in\gset-\{e,f\}$. This corresponds to the operation of coloring $e$
using $f$'s color, and uncoloring $f$.
Let $U=\{e\in\gset: x_e=0\}$ be the elements not colored under $x$. 

\begin{definition}[Edmonds Digraph]\label{def:edmonds_digraph}\label{def:source-sink}
The Edmonds digraph of a matroid $\mat = (\gset, \inds)$ and a partial coloring 
$x\in\dbrack{b}^\gset$ is a directed graph $G = G(\mat,x)=([b] \cup \gset, A)$, 
%is a directed graph with vertices $E \cup [b]$, and arcs $A(G)$, 
where $A$ consists of the arcs 

\vspace*{-3ex}
\begin{equation*}
\begin{split}
& \Bigl\{(j,e)\in[b]\times\gset: x_{e\assign j}\text{ encodes a partial coloring of $\mat$}\Bigr\}
\\ 
\cup\ &
\Bigl\{(f,e)\in\gset\times\gset: f\neq e,\ \ x_f\neq 0,\ \ 
x_{e\assign f}\text{ encodes a partial coloring of $\mat$}\Bigr\}.
\end{split}
\end{equation*}
\vspace*{-2ex}

\noindent 
Vertices in $[b]$ have no incoming arcs and are called {\em sources}. 
Vertices corresponding to elements in $U$, which are not colored under $x$, 
have no outgoing arcs, and are called {\em sinks}. 
A source-sink path %(as the name suggests) 
is a path from a source to a sink. 
\end{definition}

The color of an element $e\in\gset-U$ under $x$ is $x_e$.
For notational convenience, for a node $j\in[b]$, we %will sometimes 
say that the color of $j$ under $x$ is $j$.

\begin{definition}[Updating a coloring along a path]\label{def:update_coloring}
Let $P =e_0, e_1, \dots, e_\ell=u$ be (the vertex-set of) a path in the Edmonds digraph
$G$ terminating in a sink $u \in U$. The updated vector 
$x'=x \Delta P \in \dbrack{b}^\gset$ is defined as follows:
%\begin{equation*}
$x'_f=x_f$ for all $f\notin P$; \  
%$(x\Delta P)_f = x_f$ for all $f \neq e_i, i \geq 1$ and 
$x'_{e_i}=x_{e_{i-1}}$ for all $i=2,\ldots,\ell$; \  
%$(x\Delta P)_{e_i} = x_{e_{i-1}}$ for all $i \geq 2$. 
$x'_{e_1}=\text{(color of $e_0$ under $x$)}$ (which is $x_{e_0}$ if $e_0\in\gset$, and
$e_0$ otherwise); 
%e_0 & \text{if $f=e_1$ and $e_0\in[b]$}; \\ 
and finally, $x'_{e_0}=0$ if $e_0\in\gset$.
%\end{cases}.
%Lastly, $(x \Delta P)_{e_1} = e_0$ if $e_0 \in [b]$ and $(x \Delta
%P)_{e_1} = x_{e_0}$ if $e_0 \in E$. 
%
%We emphasize that $x'$ need not correspond to a partial $b$-coloring.
%while $x'\in\dbrack{b}^{\gset}$
%(Essentially, starting with $x'=x$, we repeatedly update 
%$x'\assign x'_{e_i\assign e_{i-1}}$ for $i=\ell,\ell-1,\ldots,1$.)
Note that if $P=u$, %(so $\ell=0$), 
then $x\Dt P=x$. 
\end{definition}

In general, $x\Dt P$ need not correspond to a partial $b$-coloring. 
%(even if $x$ encodes a partial $b$-coloring). 
But it is well known
%that updating a coloring along a certain type of source-sink path, namely  
that if $P$ is a source-sink path, and satisfies the property of being 
{\em color-chordless}, then $x\Dt P$ does correspond to a partial $b$-coloring.%
\footnote{For our purposes, we do not need to delve into the definition of
color-chordless, %and only need the consequence that $x\Dt P$ is a partial $b$-coloring
%if $P$ is a color-chordless source-sink path. 
but for completeness, we include this
definition: $P=e_0,\ldots,e_\ell$ is color-chordless, if there is no edge $(e_i,e_j)$ in
$G$, where $j>i+1$ and $e_i$, $e_{j-1}$ have the same colors under $x$.}

Arndt et al.~\cite{ArndtMPZ26} showed that the Edmonds digraph possesses a structure that
allows one to find many color-chordless paths. 
%and thus expand the partial coloring in different ways. %which we next define.
%
We introduce one other notion to help define this structure.
Say that a node $e\in\gset$ is a {\em rainbow node} with respect to a subgraph $G'$ of
$G$ if all in-neighbors of $u$ in $G'$ have distinct colors under $x$. %More 
Formally, %and precisely, 
for any two incoming arcs $(f,e),(f',e)$ of $e$ in $G'$, the colors of $f$ and
$f'$ under $x$ are different. 
%(So $x_{f}\neq x_{f'}$ if $f,f'\in\gset$; $f\neq x_{f'}$ if
%$f\in[b]$, $f'\in\gset$; $x_f\neq f'$ if $f\in\gset$, $f'\in[b]$; and $f\neq f'$ if
%$f,f'\in[b]$.) 
%(Recall that the color of $g\in[b]\cup\gset$ under $x$ is $x_g$ if $g\in\gset$, and $g$
%otherwise.) 

\begin{definition}[Color-chordless subgraph; paraphrased from~\cite{ArndtMPZ26}]
\label{def:color-chordless} 
A color-chordless subgraph %= ([b] \cup E(H), A(H))$ 
of the Edmonds digraph $G$ %([b] \cup \gset, A(G))$ 
is a subgraph $H$ with the following properties.

\begin{flitemize}
\item $H$ is a DAG that contains all the source nodes $[b]$. Every sink of $H$ is a
sink of $G$, and so corresponds to some element $u\in U$.
%where the vertices $[b] \cup E(H)$ are partitioned into layers $L_0 = [b], L_1, \dots,
%L_{\ell}$, and for all arcs $(f, e) \in A(H)$, where $f \in L_i$ and $e \in L_j$, we have
%$0 \leq i < j \leq \ell$. 
%    \item There exists an uncolored element $u \in U \cap E(H)$, i.e. $x_u = 0$ for some
%    $u \in E(H)$.
\item Every node $v$ of $H$ that is not a source has at least $b-\chi(\mat)+1$
incoming arcs in $H$, and is a rainbow node with respect to $H$.

\item Every source-sink path $P$ in $H$ is color-chordless; in particular, $x\Dt P$ is a
partial $b$-coloring for every source-sink path $P$.
\end{flitemize}
\end{definition}

\begin{lemma}[\cite{ArndtMPZ26}]\label{lemma:gm_prelim}  
Let $\mat= (\gset,\inds)$ be a matroid with a polytime independence oracle, and 
$b \geq\chi(\mat)$ be an integer.   
Let $x \in \dbrack{b}^\gset$ encode a strict partial $b$-coloring, 
i.e. there exists an element $e \in\gset$ with $x_e = 0$. Then there is a 
polytime algorithm to find a color-chordless subgraph $H$ of the Edmonds digraph 
$G(\mat,x)$. 
%of $M$ and $x$. 
\end{lemma}

\subsection{The algorithm}\label{subsec:gm_alg}
Recall that the input (as stated in Theorem \ref{thm:main_gm_CE}) is a general matroid
$\mat_1=(\gset,\inds_1)$, positive integers $b$, $d_1,\ldots,d_k$ such that
$d_1\geq\chi(\mat_1)-1$ and $b>\sum_{i=1}^kd_i$, 
%an arbitrary matroid $M_1 = (\gset, \I_1)$ such that $d_1 \geq \chi(M_1)-1$, 
and for all $i = 2, 3, \dots, k$, 
a non-empty set $\C_i\sse[b]^{\gset}$ %(encoding a collection of colorings of $\mat_i$) 
having the $(b,d_i)$-color-exchange property. 
\begin{comment}
For polytime guarantees, we also assume that we have a polytime independence oracle for
$\mat_1$, and for all $i = 2,\dots, k$, we have an efficient membership oracle for $\C_i$ 
%is represented by an efficient membership oracle, 
and can efficiently find some vector in $\C_i$. 
\end{comment}

Our algorithm maintains vectors $x^{(i)}\in\dbrack{b}^{\gset}$ for all $i\in[k]$ such that
$x^{(1)}$ encodes a partial coloring of $\mat_1$,  
%a partial coloring $x^{(1)} \in\dbrack{b}^\gset$ of $\mat_1$ and
$x^{(i)} \in \C_i$ for $i = 2,\ldots,k$, and these vectors agree in
their coloring of all elements that are colored under $x^{(1)}$; that is, 
$x^{(1)}_f=x^{(2)}_f=\ldots=x^{(k)}_f$ for all 
$f\in F = \{e \in \gset: x^{(1)}_e \neq 0\}$. 
Initially, $x^{(1)} = \vec{0}$, and $x^{(i)} \in \C_i$ for $i = 2,\ldots, k$ is
arbitrary.
We iteratively increase the size of $F$ until $F=\gset$. 
%the set of coordinates $F = \{e \in \gset : x^{(1)}_e \neq 0\}$. 
%Upon termination, once $F = E$, the
So at termination, we have $x^{(1)} = x^{(2)} = \dots = x^{(k)}$, which encodes a
$b$-coloring of $\mat_1$, and lies in $\bigcap_{i=2}^k\C_i$. 
%and we output this vector.  

To implement an iteration, we exploit the color-chordless subgraph and the color-exchange 
property of the $\C_i$'s. Essentially, a color-chordless subgraph $H$ allows us to find for
any element $e\in\gset\cap H$ lying on a source-sink path in $H$, 
$b-\chi(\mat)+1\geq b-d_1$ ways of recoloring $e$ in $x^{(1)}$ and obtaining a partial
coloring of 
$\mat_1$. For $i=2,\ldots,k$, the $(b,d_i)$-color exchange property of $\C_i$
ensures that we can find $b-d_i$ ways of recoloring $e$ in $x^{(i)}$ so that the new
vector remains in $\C_i$. Since $b>\sum_{i=1}^kd_i$, there is some color $j\in[b]$ for
which both hold. By repeatedly using this property, starting from a sink of $H$, we can
build a source-sink path $P=(e_0,e_1,\ldots,e_\ell)$ in $H$ such that $x^{(1)}\Dt P$ is a
coloring of $\mat_1$ and, for all $i=2,\ldots,k$, the vector $\bx^{(i)}$ given by 
$\bx^{(i)}_{e_r}=\text{(color of $e_{r-1}$ under $x^{(1)}$)}$ for $r\in[\ell]$ and
$\bx^{(i)}_g=x^{(i)}_g$ for all $g\in\gset-P$, lies in $\C_i$.
%and $x^{(i)}\Dt P\in\C_i$ 

%\vspace*{-1ex}
\begin{algorithm}[H]
{\small
\caption{\hfill \textnormal{// algorithm for one general matroid using exchangeable colorings}
\label{onegenalg}}
\begin{algorithmic}[1]
\Require General matroid $\mat_1=(\gset,\inds_1)$, integers $b,d_1,\ldots,d_k\geq 0$ such that
$d_1\geq\chi(\mat_1)-1$, $b>\sum_{i=1}^kd_i$, non-empty $\C_i\sse[b]^{\gset}$ having
the $(b,d_i)$-color-exchange property, for all $i=2,\ldots,k$. 

\Ensure A vector $x$ encoding a $b$-coloring of $\mat_1$ such that
$x\in\bigcap_{i=2}^k\C_i$. 

\State Initialize $x^{(1)}\assign\vec{0}$, $x^{(i)}$ to be some vector in $\C_i$ for
$i=2,\ldots,k$. 

\State Let $F=\{e\in\gset: x^{(1)}_e\neq 0\}$. \label{coloredset}

\Statex \LeftComment{We maintain the invariants: 
{\upshape (O1)} $x^{(1)}_e=x^{(2)}_e=\ldots=x^{(k)}_e$ for all $e\in F$;
{\upshape (O2)} $x^{(1)}$ is a partial coloring of $\mat_1$; and
{\upshape (O3)} $x^{(i)}\in\C_i$ for all $i=2,\ldots,k$.}

\While{$F \neq\gset$} %an iteration consists of the following steps.
%\begin{enumerate}
\label{inccolor}

\State Construct a color-chordless subgraph $H$ of $G=G\bigl(\mat_1,x^{(1)}\bigr)$ (Lemma
\ref{lemma:gm_prelim}). 

\State Find a source-sink path $P$ in $H$ 
%where $x^{(i)} \Delta P \in \C_i$ for all $i =2,\dots k$ 
as follows. 
Start with $P = u$ for a sink $u$ of $H$. 
%which satisfies this property due to invariant (3) above. 
We know that $u$ is a sink of $G$, so is not colored by $x^{(1)}$.
%\in U \cap E(H)$, which exists by the second property of a color-chordless subgraph
%(Definition \ref{def:color-chordless}). 
%\Statex \LeftComment{We maintain that $x^{(i)}\Dt P\in\C_i$ for all $i=2,\ldots,k$}

\While{$P = e, \dots, u$ is not a source-sink path}  
%\Comment{so $e \in\gset$} 
\label{onegenpath}

\Statex \quad \ \ 
\LeftComment{We maintain that $x^{(i)}\in\C_i$ for all $i=2,\ldots,k$} 

\State Find an arc $(f, e)$ of $H$ such that, for all $i=2,\ldots,k$, 
setting $x^{(i)}_e$ to the color of $f$ {\em under $x^{(1)}$} (i.e., $x^{(1)}_f$ if 
$f\in\gset$, and $f$ otherwise) and leaving the other coordinates of $x^{(i)}$ unchanged  
yields a vector in $\C_i$.
%$P'=f,P= f,e,\ldots,u$ 
%satisfies $x^{(i)} \Delta P' \in \C_i$ for all $i = 2,\dots, k$. 
%where $fP = (f, e, \dots, u)$, and then update $P \leftarrow fP$. 
(We show %in Lemma~\ref{pathextn} 
that such an arc always exists.)
\label{addpath}

\State For all $i=2,\ldots,k$, update $x^{(i)}$ by setting 
$x^{(i)}_e\assign\,\text{(color of $f$ under $x^{(1)}$)}$ and leaving the other
coordinates of $x^{(i)}$ unchanged.

\State Update $P\assign f, P$.
\EndWhile

\State Update $x^{(1)} \leftarrow x^{(1)} \Delta P$, 
%and $x^{(i)} \leftarrow x^{(i)} \Delta P$ 
%for all $i\in[k]$, 
and update $F=\{e\in\gset: x^{(1)}_e\neq 0\}$. \Comment{note that $u\in F$ now}
\label{colupdate}
\EndWhile

%\Statex \LeftComment{At this point $x^{(1)}=\ldots=x^{(k)}$.}
\State \Return $x^{(1)}$.
\end{algorithmic}
}
\end{algorithm}

%\subsection{Analysis of Algorithm~\ref{onegenalg}} \label{append-onegenalg}
\paragraph{Analysis.} 
%\subsection{Analysis}\label{subsec:gm_analysis}
Lemma~\ref{pathextn} shows that step~\ref{addpath} is well defined, so that 
%the inner while loop in 
the inner while-loop in step~\ref{onegenpath} terminates with a source-sink path in the
color-chordless subgraph. 

%In Lemma \ref{lemma:path_extend}, we show step 2 of the algorithm is well-defined. In
%Lemma \ref{lemma:gm_invariant}, we show that the algorithm invariant is maintained, and
%the size of $F = \{e \in E : x_e^{(1)} \neq 0\}$ increments on each iteration. We then
%prove Theorem \ref{thm:main_gm_CE}. 

\begin{lemma} %[Path Extension]
\label{lemma:path_extend} \label{pathextn}
Step~\ref{addpath} is well-defined. Suppose $P = e, \dots, u$
is not a source-sink path in $H$ and $x^{(i)}\in\C_i$ for all $i=2,\ldots,k$. 
Then there is an arc $(f,e)$ of $H$ such that, for all $i=2,\ldots,k$, setting $x^{(i)}_e$
to the color of $f$ under $x^{(1)}$ and leaving the other coordinates of $x^{(i)}$
unchanged, yields a vector in $\C_i$.
%\Delta P' \in \C_i$ for all 
%$i= 2,\dots, k$, where $P'=f, P$. 
%$x^{(i)} \Delta (fP) \in \C_i$ for all $i = 2, 3, \dots, k$. 
\end{lemma}

\begin{proof} %{Lemma~\ref{pathextn}}
%We proceed by induction. For the base case, note that $x^{(i)} \Delta (u) = x^{(i)} \in
%\C_i$ for all $i = 2, 3, \dots, k$. Next, assume $x^{(i)} \Delta P \in \C_i$ for all $i =
%2, 3, \dots, k$ for some intermediate path $P = (e, \dots, u)$ where $e \in E(H)$. 
%Let $\bx^{(i)}=x^{(i)}\Dt P$ for $i=2,\ldots,k$.
%fourth property of a color-chordless subgraph (Definition \ref{def:color-chordless})
%states that for every element $e \in E(H)$, there exist $b-\chi(M)+1$ arcs $A_e = \{(f, e)
%\in A(H) : f \in [b] \cup E(H)\}$, where the source $f \in [b] \cup E(H)$ of each arc $(f,
%e) \in A(H)$ is a different color. 
For all $i = 2,\dots, k$, since $\C_i$ has the $(b, d_i)$-color-exchange property and
$x^{(i)}\in\C_i$, 
%so for element $e \in E(H)$ 
there are at least $b-d_i$ indices in $[b]$ such that changing
$x^{(i)}_e$ to any one of these indices and leaving $x^{(i)}_g$
unchanged for all $g \in \gset - \{e\}$ still yields a vector in $\C_i$. 
By the properties of a color-chordless subgraph, 
since $e$ is not a source, it has at least $b-\chi(\mat)+1\geq b-d_1$ incoming arcs in
$H$, and is a rainbow node with respect to $H$. Thus, the colors of the in-neighbors of
$e$ yield a palette of least $b-d_1$ colors. Since $b-d_1>\sum_{i=2}^kd_i$, it follows that
there is some incoming arc $(f,e)$ in $H$ such that, for every $i=2,\ldots,k$, setting
$x^{(i)}_e$ to the color of $f$ under $x^{(1)}$, 
%(which is $x^{(1)}_f$ if $f\in\gset$ and $f$ otherwise), 
and leaving the other coordinates of $x^{(i)}$ unchanged, yields a vector
in $\C_i$. 
%Taking $P'=f, P$, note that these new vectors are precisely $x^{(i)}\Dt P'$,
%$i=2,\ldots,k$. This completes the proof.  
\end{proof}
%Note that step $2$ of the algorithm terminates, because the color-chordless subgraph $H$
%is a DAG, so the path $P = (e, \dots, u)$ will eventually have $e \in [b]$ and become a
%source-sink path. 

\begin{proofof}{Theorem \ref{thm:main_gm_CE}}
We argue that invariants (O1)--(O3) hold, and that $|F|$ increases by $1$ in every 
iteration. Consequently, the outer while-loop (step~\ref{inccolor}) terminates in 
$|\gset|$ iterations, and the output vector corresponds to a $b$-coloring of $\mat_1$ that
lies in $\bigcap_{i=2}^k\C_i$.

Suppose (O1)--(O3) at the start of an iteration of the outer while-loop
(step~\ref{inccolor}). 
%First, 
%Note that the inner while-loop in step~\ref{onegenpath} must terminate, since $H$
%is a DAG. 
By Lemma~\ref{pathextn}, 
%if (I3) holds at the start of the innter while-loop in step~\ref{onegenpath}, then 
(O3) holds across all iterations of the inner while-loop, and therefore also
holds at step~\ref{colupdate}. So (O3) holds at the end of an iteration of the outer
while-loop. 
%we maintain he property that $x^{(i)}\in\C_i$ for all
%$i=2,\ldots,k$. 
(O2) holds since when we get to step~\ref{colupdate}, $P$ is a source-sink path
in the color-chordless subgraph $H$.
Finally, (O1) holds and $|F|$ increases by $1$, because by the end of
step~\ref{colupdate}, we have updated $x^{(1)}, x^{(2)}, \ldots, x^{(k)}$ in a similar
fashion: %if $P$ is the path terminating in a sink $u\in H$ found by running the
%inner-while loop, then 
for every arc $(f,e)$ on the source-sink path $P$ found by running the inner-while loop, 
and every $i\in[k]$, we have set
$x^{(i)}_e$ to be the color of $f$ under $x^{(1)}$. Therefore, if (O1) holds at the start
of an iteration of the outer while-loop, then it also holds at the end of the iteration.

Also, $|F|$ increases by $1$, since at the start of the iteration of the
outer while-loop, $u$ was not colored in $x^{(1)}$, whereas now it is
colored by $x^{(1)}$. %and $x^{(1)}_u=x^{(2)}_u=\ldots=x^{(k)}_u$. 

\begin{comment}
By Lemma \ref{lemma:gm_invariant}, the algorithm terminates with a coloring $x^{(1)} \in
[b]^E$ of $M_1$ where $x^{(i)} \in \C_i$ for $i = 2, 3, \dots, k$ and
$x^{(1)}_e=x^{(2)}_e=\ldots=x^{(k)}_e$ for the set of coordinates $F = \{e \in \gset :
x^{(1)}_e \neq 0\} = E$. Thus $x = x^{(1)} = x^{(2)} = \dots = x^{(k)}$ is a coloring of
$M_1$ such that $x \in \bigcap_{i=2}^k \C_i$. 
\end{comment}

%\medskip
The polynomial-time guarantee follows because:
(1) the initial vectors $x^{(i)}\in\C_i$ for $i=2,\ldots,k$ can be found in polytime;
(2) the color-chordless subgraph can be found in
polytime given a polytime independence oracle for $\mat$ (Lemma~\ref{lemma:gm_prelim});
and 
(3) each iteration of the inner-while loop requires a
polynomial number of independence-oracle queries to $\mat_1$ and membership queries to 
$\C_i$ for $i = 2,\dots, k$. 
%and there are a polynomial number of iterations, so the algorithm to
%compute $x$ terminates in polynomial time. 
\end{proofof}

\subsubsection*{Acknowledgments.} 
AI was not used to obtain any of the results, or in the writing of the paper. 
AI use was limited to finding some background material on field extensions and
tensor products.

%Used in literature search for preliminaries but not in main results. Still need to add
%citations to preliminaries. 

%\bibliographystyle{alpha}
\bibliographystyle{abbrv}
\bibliography{matcolortp}

\appendix

%\section{Proofs omitted from Section~\ref{prelim}} \label{append-prelim}

\section{Proof of Lemma~\ref{tpunifequiv}} \label{append-prelim}
%\begin{proofof}{Lemma~\ref{tpunifequiv}}
%[$\implies$]
%Let $\rk$ denote the rank function of $N$.
First, suppose that $N=\mat\otimes U_{a,b}$. 
%Then properties (a) and (b) follow simply from the definition of tensor product. 
Then, for any $X\sse\gset, Y\sse[b]$, we have 
$\rk_N(X\times Y)=\rk_{\mat}(X)\cdot\min\{|Y|,a\}$. 
So for any $e\in\gset$ and any $Y\sse[b]$, we have $\rk_N(\{e\}\times Y)=\min\{|Y|,a\}$
(since $\mat$ is loopless), which shows that $N\vert_{\{e\}\times[b]}$ is isomorphic to
$U_{a,b}$; this shows property (a). 
For property (c), we need to show that $S\sse\gset\times Y$ is independent in
$N$ iff 
$S_j:=\{e\in\gset: (e,j)\in S\}$ is independent in $\mat$ for all $j\in Y$.
%The special case when $|Y|=1$, i.e., property (b), follows since if $Y=\{j\}$, then
%$S=S_j\times\{j\}$ and $\rk_N\bigl(S_j\times\{j\}\bigr)=\rk_{\mat}(S_j)$.
%Suppose $|Y|>1$.
If $S$ is $N$-independent, then for all $j\in Y$, we have that $S_j\times\{j\}\sse S$
is $N$-independent, and since $\rk_N\bigl(S_j\times\{j\}\bigr)=\rk_{\mat}(S_j)$, this
implies that $S_j$ is $\mat$-independent.
Conversely, suppose $S_j$ is $\mat$-independent for all $j\in Y$. 
%
%For the third criterion, it suffices to show the claim for $S = [a]$ by symmetry. Suppose
%$I$ is independent in $N|_{E \times [a]}$. Let $I_j = \{e : (e, j) \in I\}$ for each $j
%\in [a]$. By the second criterion $I_j \in \mathcal{I}$ for each $j \in [a]$, so $I$ is
%independent in the $a$-fold direct sum of $M$. Now suppose $I$ is independent in the
%$a$-fold direct sum of $M$. 
Extend $S_j$ to a basis $B_j$ for all $j\in Y$, and let 
$T = \bigcup_{j\in Y}(B_j\times\{j\})$. Note that $T\supseteq S$.
%Since $B_j$ is $\mat$-independent, it follows that $B_j\times\{j\}$ is $N$-independent. 
Then $B_j\times\{j\}$ spans $\gset\times\{j\}$ in the matroid $N$, and hence $T$ spans
$\gset\times Y$ in $N$ (by Lemma~\ref{spprops} (a)). 
Therefore, $\rk_N(T)=\rk_N(\gset\times Y)=\rk_M(\gset)|Y|$. But we
also have $|T|=\rk_M(\gset)|Y|$. Therefore, $T$ is $N$-independent, and hence $S$ is
$N$-independent.  

%\end{proofbox}

\medskip
%\begin{proofbox}($\impliedby$)
Now suppose that $N$ satisfies properties (a)--(c). 
Let $X\sse\gset$ and $Y\gset[b]$. Let $Y'\sse Y$ be such that $|Y'|=\min\{|Y|,a\}$.
%Note that $Y'$ spans $Y$ in $U_{a,b}$.
We argue that $\rk_N(X\times Y)=\rk_N(X\times Y')=\rk_{\max}(X)|Y'|$, which will show that
$N=\mat\tp U_{a,b}$.
Since $|Y'|\leq a$, by property (c), we have that $\gset\times Y'$ is isomorphic to the
$|Y'|$-fold direct sum of $\mat$, so $\rk_N(X\times Y')=\rk_{\mat}(X)|Y'|$.
So if $|Y|\leq a$, we are done since $Y'=Y$. Otherwise, $Y'$ spans $[b]$ in $U_{a,b}$, and
so by property (a) $\{e\}\times Y'$ spans $\{e\}\times[b]$ in the matroid $N$ for all
$e\in\gset$. It follows $X\times Y'$ spans $X\times[b]$, and hence $X\times Y$ in
$N$. Thus, $\rk_N(X\times Y)=\rk_N(X\times Y')$.
\hfill \qed
%\end{proofof}

\end{document}